\documentclass[journal=jpclcd,manuscript=letter]{achemso}

\usepackage[version=3]{mhchem} 
\usepackage[utf8]{inputenc}
\usepackage{chemfig}
\usepackage[T1]{fontenc} 
\usepackage{graphicx}
\usepackage{dcolumn}
\usepackage{siunitx}
\DeclareSIUnit\angstrom{\text{Å}}
\usepackage{amsmath}
\usepackage{cmbright}
\usepackage{multirow}
\usepackage{xcolor}
\usepackage[ruled]{algorithm2e}
\usepackage{hyperref}
\hypersetup{
    colorlinks=true,
    linkcolor=cyan,
    filecolor=magenta,      
    urlcolor=cyan,
    citecolor=cyan,
    }
    
\DeclareMathVersion{sans}
\SetSymbolFont{operators}{sans}{OT1}{cmbr}{m}{n}
\SetSymbolFont{letters}{sans}{OML}{cmbr}{m}{it}
\SetSymbolFont{symbols}{sans}{OMS}{cmbr}{m}{n}
\SetMathAlphabet{\mathit}{sans}{OT1}{cmbr}{m}{sl}
\SetMathAlphabet{\mathbf}{sans}{OT1}{cmbr}{bx}{n}
\SetMathAlphabet{\mathtt}{sans}{OT1}{cmtl}{m}{n}
\SetSymbolFont{largesymbols}{sans}{OMX}{cmbr}{m}{n}

\mathversion{sans}

\SectionNumbersOn

\usepackage{textgreek}

\author{Jasmine Bone}
\affiliation[UB]{School of Chemistry, University of Bristol, Bristol BS8 1TS, United Kingdom}
\author{Andrew J. Orr-Ewing}
\affiliation[UB]{School of Chemistry, University of Bristol, Bristol BS8 1TS, United Kingdom}
\author{Basile F. E. Curchod}
\email{basile.curchod@bristol.ac.uk}
\affiliation[UB]{School of Chemistry, University of Bristol, Bristol BS8 1TS, United Kingdom}
\author{Daniel Hollas}
\email{daniel.hollas@bristol.ac.uk}
\affiliation[UB]{School of Chemistry, University of Bristol, Bristol BS8 1TS, United Kingdom}

\title{CC2/3: A practical alternative to CC3 for excited-state calculations and benchmarking}

\begin{document}

\begin{tocentry}

\includegraphics[width=1.0\textwidth]{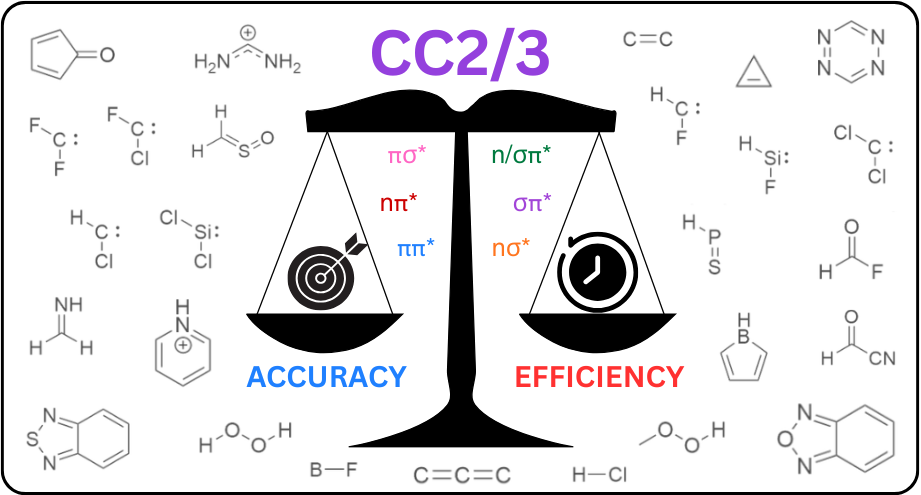}

\end{tocentry}

\begin{abstract}
The present work assesses the accuracy and the scaling of the composite electronic-structure approach CC2/3 for valence electronic excitation energies and oscillator strengths. CC2/3 improves the result of a small-basis CC3 calculation by computing a basis-set correction at the CC2 level. CC2/3 was benchmarked against CC2, CCSD, and CC3 across a chemically diverse set of 33 singlet transitions spanning 26 organic molecules, and its accuracy \textit{versus} computational scaling was tested by focusing on the vertical transition to S$_1$($n\pi^\ast$) of s-\textit{trans}-acrolein, microsolvated with up to 8 water molecules.
The results of these tests show that CC2/3 can be used as an alternative strategy to benchmark electronic-structure methods for low-lying excited electronic states, as the method recovers near-CC3 accuracy at substantially reduced computational cost.
We also highlight the potential pitfalls of CC2/3 when modelling Rydberg and doubly-excited states. 
\end{abstract}

Achieving an accurate and reliable description of excited electronic states remains one of the longstanding challenges in computational photochemistry, owing to the diverse electronic character and complex correlation effects that govern these states.\cite{https://doi.org/10.1002/wcms.1517,dreuw2026opinion}
As theoretical studies increasingly target larger and more chemically complex systems --- such as photoactive molecules in complex environments (e.g., aqueous aerosols, emissive layer in OLEDs, protein environment) --- there is a growing demand for electronic-structure methods capable of simultaneously delivering robust accuracy and computational efficiency. 
In particular, electronic excitation energies and transition dipole moments (oscillator strengths) are key quantities for developing deeper understanding of photochemical and photophysical processes. 
\cite{turro2009principles, Merchan200535, Loos_2020, https://doi.org/10.1002/wcms.1517, robb2018theoretical,matsika2021trpes, janos2023controls, doi:10.1021/acs.jctc.4c01008} 

A large number of electronic-structure approaches have been developed to tackle excited electronic states, each occupying a different position on the cost-accuracy landscape. Density-based approaches such as linear-response time-dependent density functional theory (LR-TDDFT) \cite{tddftcarsten, casida95, petersilka96} alongside low-order wavefunction methods such as second-order algebraic diagrammatic construction (ADC(2)) \cite{dreuw2015algebraic} and coupled-cluster singles and approximate doubles (CC2) \cite{christiansen95,sneskov2012excited} are among the most widely used methods in photophysical applications. These approaches provide computationally affordable access to excited-state properties for medium-to-large molecular systems with generally reasonable accuracy. \cite{gonzalez2012progress, laurent2013td, prlj2025bestpractices, marsili2021caveat, loos2018mountaineering, doi:10.1021/acs.jctc.0c01228} However, their accuracy may vary substantially depending on the electronic character of the electronic state under consideration. In particular, electronic states with a doubly-excited character or with a significant multiconfigurational character remain challenging for these methods. \cite{adamo2013calculations, gonzalez2012progress, prlj2025bestpractices, doi:10.1021/acs.jctc.0c01146, marsili2021caveat, doi:10.1021/acs.jctc.0c00154, 10.1063/1.2889385, doi:10.1021/acs.jctc.9b00676} Equation-of-motion (EOM) coupled-cluster singles and doubles (CCSD) \cite{comeau93eomccsd, eom} is often  the `workhorse' for excited-state calculations, yielding reliable energies and excited-state properties for excitations dominated by single excitation character. \cite{Loos_2020, eom} Although considered more robust than lower-order methods, CCSD can still struggle to reliably predict charge-transfer (CT) states, doubly-excited, and near-degeneracy states. \cite{10.1063/1.2889385, https://doi.org/10.1002/anie.201916381} Higher-level coupled-cluster approaches, such as CC3 \cite{10.1063/1.473322,sneskov2012excited} and CCSDT \cite{bartlett87ccsdt, scuseria88ccsdt}, substantially improve the description of excited electronic states through the inclusion of higher-order correlation effects. \cite{doi:10.1021/acs.jctc.0c00686, koch95ccx-hierarchy}
CC3 in particular has recently been recognised as a `gold standard' for the calculation of excited-state properties for states dominated by single excitations in small- to medium-sized systems. \cite{loos2020mountaineering, doi:10.1021/acs.jctc.7b01224} However, the steep computational scaling and large memory demands associated with these methods severely hinder their routine application, typically restricting their use to high-level reference calculations, for small-to-medium systems. 

Composite and basis-set-corrected approaches provide an attractive strategy for bridging the gap between computational affordability and high-level accuracy. The underlying concept of composite correction is not new (see Refs.~\citenum{doi:10.1021/acs.jpclett.9b03652, https://doi.org/10.1002/cphc.200800718, Oruganti01122016, https://doi.org/10.1002/qua.25892, 10.1063/5.0156317, C8CP00199E, loos2025questdatabasehighlyaccurateexcitation}) and has previously been employed in the construction of theoretical best estimates (TBEs) for excitation energies.\cite{10.1063/1.2889385, Silva-Junior10022010, loos2022mountaineering, doi:10.1021/acs.jctc.8b01205, doi:10.1021/acs.jctc.0c00227, https://doi.org/10.1002/wcms.1517, doi:10.1021/acs.jctc.1c00226, doi:10.1021/acs.jpca.1c08524, loos2025questdatabasehighlyaccurateexcitation} The idea is to calculate energies with a high-level electronic-structure method using a small basis set, and then to correct for the basis-set incompleteness with a cheaper electronic-structure method employing a large basis set.  
The success of these composite strategies, particularly for excitation energies, suggests that carefully designed composite schemes may be capable of exploiting error cancellation in lower-order calculations. 

In this context, the CC2/3 composite approach appears to be an attractive compromise to benchmark other electronic-structure methods for excited electronic states of small- to medium-size molecules. 
In the CC2/3 approach, the electronic excitation energies of a CC3 calculation with a small basis set are corrected by the energy difference between CC2 calculations with a larger basis set:

\begin{equation}
    E_{\text{CC2/3}} = E_{\text{CC3}}^{\text{small}} + (E^{\text{large}}_{\text{CC2}} - E^{\text{small}}_{\text{CC2}}) \,
    \label{eq:cc2-3-energy}
\end{equation}

where $E_{\text{CC2}}^{\text{large}}$ is the excitation energy to a given excited electronic state obtained with CC2 and a large basis set, $E^{\text{small}}_{\text{CC3}}$ is the excitation energy to the same electronic state but obtained with CC3 and a small basis set, and $E^{\text{small}}_{\text{CC2}}$ is the CC2 excitation energy to the electronic state with the same small basis set as used for CC3. CC2/3 oscillator strengths ($f$) are determined from:

\begin{equation}
    f_{\text{CC2/3}} = f^{\text{small}}_{\text{CC3}} \times \frac{f^{\text{large}}_{\text{CC2}}}{f_{\text{CC2}}^{\text{small}}}\, 
    \label{eq:cc2-3-osc}
\end{equation}
where the terms have a similar definition as for Eq.~\eqref{eq:cc2-3-energy}, but using the oscillator strength between the ground and excited electronic state of interest.

CC2/3 was highlighted for its general accuracy\cite{Silva-Junior10022010} and demonstrated an excellent performance for the theoretical determination of the photoabsorption cross-sections of Criegee intermediates.\cite{C8CP00199E} 
More recently, we have shown its accuracy for $n\pi^*$ transitions in ketones and aldehydes.\cite{jbone25darkstates} However, the general robustness of CC2/3 has not yet been established.

In this Letter, we examine the performance of CC2/3 across a chemically diverse benchmark set of valence excited electronic states, examining the overall accuracy of CC2/3 relative to CC3/aug-cc-pVTZ (taken as a reference), CC2/aug-cc-pVTZ, and CCSD/aug-cc-pVTZ. 
We then analyse the computational efficiency and accuracy of CC2/3 in comparison to CC3, CC2, and CCSD for \textit{s-trans}-acrolein microsolvated by an increasing number of water molecules. The influence of the small basis set used for the CC3 calculation in CC2/3 on excitation energies and oscillator strengths is then investigated in order to evaluate the practical applicability of the method to larger molecular systems. Finally, we discuss the regimes where CC2/3 is expected to be robust and some potential failure modes of this composite approach.\footnote{We note that the EOM-CC framework is used throughout this work, and the SI offers a discussion on the differences observed between the LR-CC and EOM-CC frameworks for oscillator strengths.}

\begin{figure}[H]
     \centering
     \includegraphics[width=\textwidth]{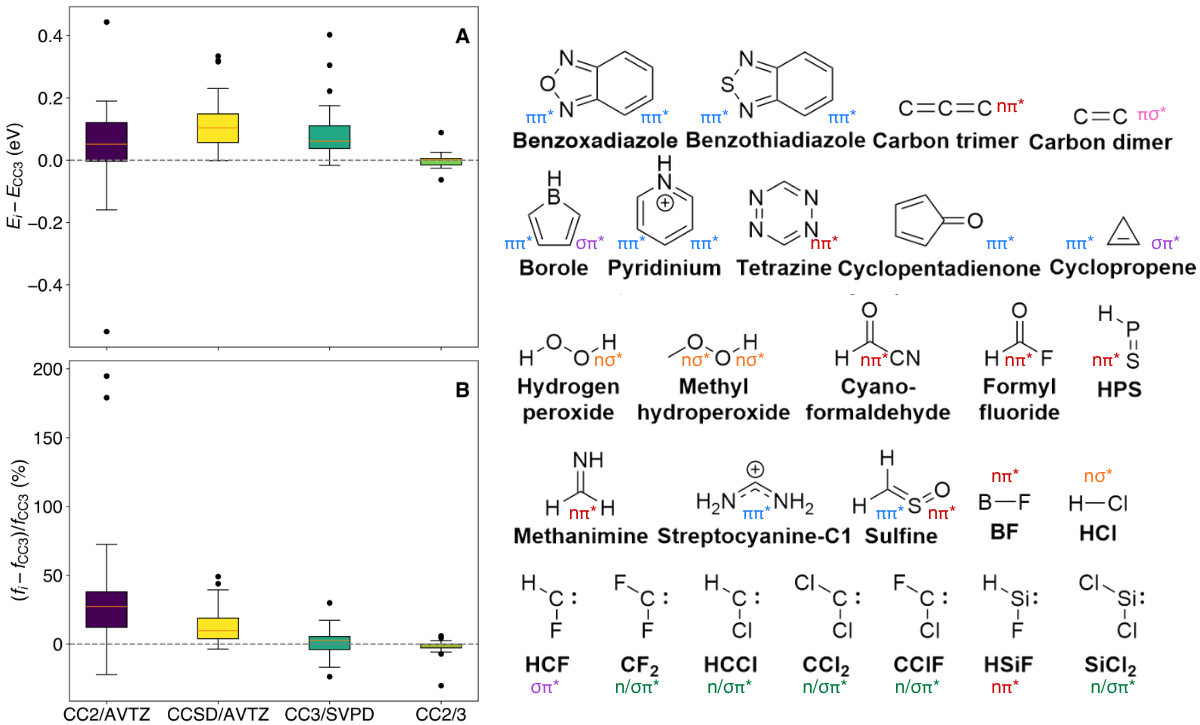}
     \caption{Box plots reporting errors between CC2/aug-cc-pVTZ, CCSD/aug-cc-pVTZ, CC3/def2-SVPD, and CC2/3 (large = aug-cc-pVTZ; small = def2-SVPD), relative to CC3/aug-cc-pVTZ, for the excitation energies (A) and the oscillator strengths (B) of 33 singlet transitions from the 26 molecules shown on the right panel. 
     The orange line represents the median, the ends of the box are defined by Q1 (25th percentile) and Q3 (75th percentile) and the whiskers represent the minimum and maximum calculated values (excluding outliers). The outliers (indicated by black dots) are determined using the upper and lower limits defined as UL = Q3 $+ 1.5 \times \left| \mathrm{Q}3 - \mathrm{Q}1\right|$ and  LL = $\mathrm{Q}1 - 1.5 \times \left| \mathrm{Q}3 - \mathrm{Q}1\right|$, respectively.}
     \label{fig:validation}
\end{figure}

We begin by examining the performance of CC2/3 across a benchmark set composed of 33 singlet transitions across 26 organic molecules, including 11 $\times$ ($\pi\rightarrow\pi^\ast)$, 8 $\times$$(n\rightarrow\pi^\ast)$, 6 $\times$ $(n/\sigma\rightarrow\pi^\ast)$, 4 $\times$ $(n\rightarrow\sigma^\ast)$, 3 $\times$$(\sigma\rightarrow\pi^\ast)$, and 1 $\times$ $(\pi\rightarrow\sigma^\ast)$ transitions (Figure~\ref{fig:validation}, right). 
The selected molecules span a broad range of chemical motifs, including heteroaromatics, strained rings, ions, small carbon clusters, main-group multiple bonds, and reactive intermediates (e.g., peroxides, carbenes, and imines).

\begin{table}[H]
    \centering
    \caption{Mean signed error (MSE), standard deviation of the errors (SDE), mean signed relative error (MSRE), and standard deviation of the relative errors (SDRE) with respect to the CC3/aug-cc-pVTZ reference method for calculated excitation energies (left) and normalised oscillator strengths (right) for the 33 singlet transitions depicted in Figure~\ref{fig:validation}.}
    \label{tbl:stats}
    \begin{tabular}{lcc|cc}
    \hline
    \multicolumn{1}{c}{\multirow{2}{*}{\textbf{Method}}} & \multicolumn{2}{c|}{\textbf{Excitation energy (eV)}} & \multicolumn{2}{c}{\textbf{Oscillator strength (\%)}} \\ \cline{2-5} 
    \multicolumn{1}{c}{} & \textbf{MSE} & \textbf{SDE} & \textbf{MSRE} & \textbf{SDRE} \\ \hline
    \textbf{CC2/AVTZ} & 0.045 & 0.152 & 33.1 & 45.1 \\
    \textbf{CCSD/AVTZ} & 0.115 & 0.089 & 14.5 & 14.5 \\
    \textbf{CC3/SVPD} & 0.087 & 0.089 & 1.1 & 10.4 \\
    \textbf{CC2/3} & -0.002 & 0.024 & -2.1 & 5.7 \\ \hline
    \end{tabular}
\end{table}

Let us first focus on the results for the excitation energies (Figure~\ref{fig:validation}A and Table~\ref{tbl:stats} for corresponding statistics). The CC2/3 distribution of errors is closely located around zero, indicating improved robustness and reduced variance compared to the results obtained for CC2. The mean signed error (MSE) of CC2/3 is -0.002 eV, demonstrating an essentially unbiased description. 
Simultaneously, the standard deviation of the errors (SDE) of CC2/3, $0.024$ eV, spotlights the consistency and reliability of CC2/3 excitation energies across the test set. It is instructive to bring the performance of CC2/3 in light of the results obtained by the two methods forming this composite method, namely CC2/aug-cc-pVTZ and CC3/def2-SVPD. CC2/aug-cc-pVTZ exhibits an MSE of 0.045 eV and the most pronounced SDE of all methods tested with 0.152 eV, as expected from earlier work.\cite{winter2013benchmarks} Moving to CC3/def2-SVPD leads to an increase of the MSE (0.087 eV) but a reduction of the spread of the errors, with an SDE of 0.089 eV. Interestingly, the same molecular systems identified as outliers for CC2/aug-cc-pVTZ remain outliers with CC2/3 - namely carbon dimer (0.089 eV) and methyl hydroperoxide (-0.063 eV). 
However, the deviation from the reference for these outliers is reduced substantially with CC2/3. Hence, the results above show that CC2/3 provides a significant improvement for excitation energies over its components. CC2/3 also outperforms CCSD/aug-cc-pVTZ for this benchmark set, as CCSD leads to the largest MSE for all methods tested (0.115 eV) but with a smaller spread of errors than CC2/aug-cc-pVTZ (SDE of 0.089 eV) -- a behaviour consistent with the findings of earlier studies.\cite{jbone25darkstates,loos2020mountaineering} 

We now turn our attention to the results for the oscillator strengths of these transitions (Figure~\ref{fig:validation}B and Table~\ref{tbl:stats} for corresponding statistics). Due to the diversity of transitions in the test set, oscillator strengths are shown as normalised deviations with respect to the high-level CC3 reference (expressed as a percentage), as the oscillator strengths vary over many orders of magnitude across the dataset (see Figure S2 for the absolute deviations).
CC2/3 gives an essentially unbiased description of oscillator strengths, with only a small tendency towards underestimation (mean signed relative error, MSRE, of $-2.1$\%) and a high consistency to describe the oscillator strength (standard deviation of the relative error, SDRE, of 5.7\%). 
CC2/3 leads to a significant improvement in the description of oscillator strengths in comparison to CC2/aug-cc-pVTZ (MSRE=33.1\% and SDRE=45.1\%) and reduces the standard deviation of errors observed with CC3/def2-SVPD (SDRE=10.4\%).
The mean relative error of CC3/def2-SVPD (MSRE=1.1\%) is smaller than that of CC2/3. CC2/3 does exhibit three outliers for oscillator strengths. The largest deviation is observed for cyclopropene, with a CC2/3 error of $-30.1$\%.
The oscillator strength for the S$_1$($n\sigma^\ast$) transition of methyl hydroperoxide that was identified as outlying for CC2 oscillator strengths remains outlying for CC2/3 but with a reduced relative error of 6.1\% (from 179.1\% with CC2).
As for the case of excitation energies, CC2/3 provides on average more reliable oscillator strengths than CCSD/aug-cc-pVTZ, the latter returning an MSRE and an SDRE of 14.5\%.

Now that we have established the accuracy of CC2/3, we need to determine its position on the cost-accuracy landscape. To evaluate this, we utilized \textit{s-trans}-acrolein microsolvated by an increasing number of water molecules (up to 8) as a model system, specifically focusing on the S$_1$($n\pi^\ast$) transition. 
In order to make CC3 computationally feasible for larger systems, we chose a smaller reference basis set, aug-cc-pVDZ instead of aug-cc-pVTZ, and we used def2-SVP as the small basis set for CC2/3. Even then, we were only able to calculate the reference CC3 result for acrolein microsolvated with up to five water molecules. 

  \begin{figure}[ht!]
     \centering
     \includegraphics[width=\textwidth]{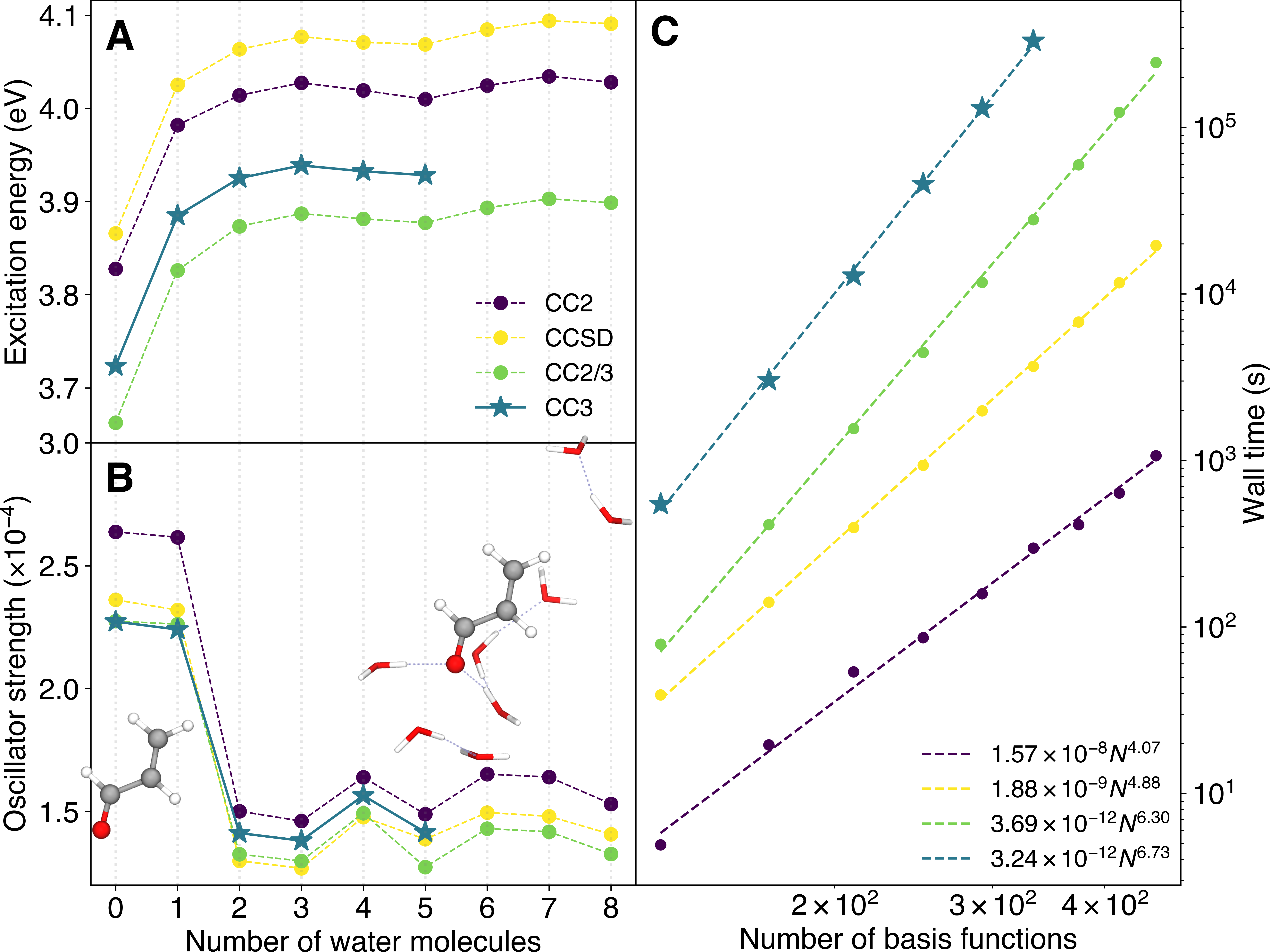}
     \caption{Excitation energies (A) and oscillator strengths (B) for CC2, CCSD, CC2/3, and CC3 for the S$_1$($n\pi^\ast$) transition of \textit{s-trans}-acrolein, microsolvated by an increasing number of water molecules. CC2, CCSD, and CC3 calculations use the aug-cc-pVDZ basis set. The large basis set for CC2/3 is aug-cc-pVDZ and the small basis set is def2-SVP. Molecular geometries of unsolvated acrolein and acrolein with 8 water molecules are given as insets in panel B. (C) Power-law fitted plots showing the scalability of the tested coupled-cluster methods alongside CC2/3. Dashed lines represent the effective computational scaling of each method (in the form of $AN^B$, where $A$ is the prefactor, $N$ is the number of basis functions and $B$ is the scaling exponent). Both wall time and the number of basis functions are plotted on a logarithmic scale.}
     \label{fig:scalability}
 \end{figure}

As shown in Figures~\ref{fig:scalability}A and B, CC2/3 reproduces the system-size dependence of both excitation energies and oscillator strengths observed with common coupled-cluster methods.
CC2 and CCSD consistently overestimate the S$_1$($n\pi^\ast$) transition energy relative to CC3, in agreement with previous benchmarking studies for both methods. \cite{loos2018mountaineering, loos2020mountaineering, 10.1063/1.2889385, doi:10.1021/ct500495n, jbone25darkstates}. 
The CC2/3 deviations from CC3 are substantially smaller than those of either CC2 or CCSD across the microsolvation series.
All methods yield oscillator strengths that remain close to the CC3 result (besides the sizeable overestimation of CC2 for 0 and 1 water molecule).

Figure~\ref{fig:scalability}C shows the effective computational cost and scaling of CC2, CCSD, CC2/3, and CC3, determined from a power-law fit (see SI for the details of the wall time determination and hardware specification).
CC2 exhibits the lowest effective scaling ($N^{4.07}$), followed by CCSD ($N^{4.88}$), while CC3 shows the steepest increase in cost ($N^{6.73}$). The determined effective scaling for these methods is consistent with the known formal scalings.\cite{koch95ccx-hierarchy}.
The composite CC2/3 approach ($N^{6.30}$) sits between the scaling of CC3 and CCSD, albeit closer to CC3 due to the calculation containing a CC3 component.
In terms of absolute time savings, the computational advantage of CC2/3 over CC3 becomes more pronounced with increasing system size.
For illustration, for the acrolein microsolvated with 5 water molecules, the CC3 calculation took 92 hours, while CC2/3 took only 8 hours.

\begin{figure}[H]
     \centering
     \includegraphics[width=0.75\textwidth]{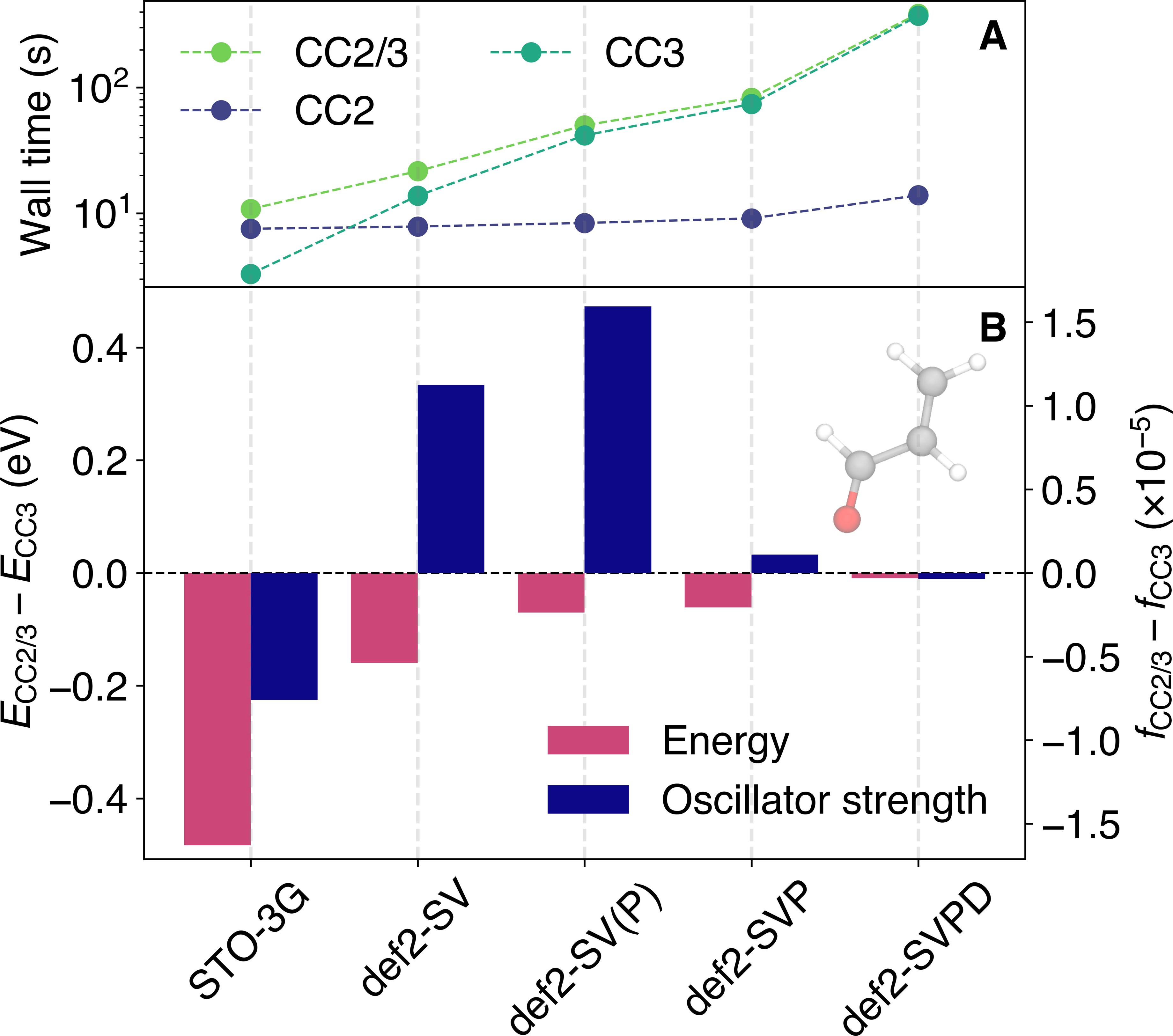}
     \caption{(A) Wall time (seconds, logarithmic scale) as a function of basis set used for the 'small' component of the CC2/3 calculation, comparing CC2, CC3, and the combined wall time for CC2/3. CC2 contains the contribution of the CC2/aug-cc-pVDZ calculation as well as the 'small' component contribution. CC3 is CC3/small only. For reference, the CC2/aug-cc-pVDZ calculation took 4.91 s and the CC3/aug-cc-pVDZ ran for 545.97 s. (B) Deviation in CC2/3 excitation energy (eV, left axis) and oscillator strength ($\times 10^{-5}$, right axis) relative to CC3/aug-cc-pVDZ across the tested small basis sets. All calculations are for unsolvated acrolein (inset in panel B).}
     \label{fig:small-basis}
 \end{figure}

The simple test case presented above highlights the favourable position that CC2/3 occupies on the cost-accuracy landscape. However, CC2/3 still cannot be considered a 'cheap' method, and one may wonder how small the basis set used for CC3 part of the calculation can be to further reduce the computational cost of this composite approach. Two promising combinations of basis sets have been demonstrated in earlier parts of this Letter -- aug-cc-pVTZ with def2-SVPD and aug-cc-pVDZ with def2-SVP -- but other basis set combinations are also possible. Figure~\ref{fig:small-basis} demonstrates the effect of using various small basis sets on the overall wall-time (A) and accuracy (B) for the composite CC2/3 calculation compared to CC3/aug-cc-pVDZ for the S$_1$($n\pi^\ast$) transition of \textit{s-trans}-acrolein without solvation. The large basis set used in all cases was aug-cc-pVDZ.

Figure~\ref{fig:small-basis}A shows how the computational wall-time for CC2/3 is dominated by the CC3 calculation with the small basis set, while CC2 (for both large and small basis sets) only contributes nominally. Consequently, a judicious choice of small basis set is critical for achieving maximum computational savings while preserving the accuracy of the CC2/3 result.

Figure~\ref{fig:small-basis}B shows that the accuracy of calculated CC2/3 excitation energies improves systematically with basis set size.
In contrast, the calculated oscillator strengths show a less systematic dependence on basis size, with the largest deviations occurring for intermediate basis-sets def2-SV and def2-SV(P). Overall, def2-SVP and def2-SVPD provide the best compromise for oscillator strength calculations. It should be noted that the absolute differences in oscillator strengths remain small across all basis sets considered (on the order of $10^{-5}$), due to the n$\pi^*$ nature of the S$_1$ transition. If excitation energy is the primary quantity of interest, however, then the intermediate basis sets may still be appropriate. 
The analysis here is based on a single molecule and a single excited state (S$_1$($n\pi^\ast$)); its purpose is not to necessarily highlight a universally optimal small basis set, but rather to demonstrate how an appropriate small basis set can be chosen to balance accuracy and computational efficiency for a given molecule.

Now that we have demonstrated the accuracy and computational cost of CC2/3 in comparison to other coupled-cluster approaches, it is important to discuss the limitations of this approach. The composite approach relies on the accurate mapping of excited electronic states between the underlying CC2 and CC3 calculations, performed with different basis sets. This mapping can become problematic for Rydberg states and electronic states with significant valence-Rydberg mixing, where state reordering is common. In these situations, a manual inspection of natural transition orbitals is required to ensure that there is a correct mapping between CC2 and CC3, across basis sets. 

The performance of CC2/3 for Rydberg transitions is also less predictable than for predominantly valence excitations. For example, the description of the S$_2$($n3s$) state of carbonic acid is significantly improved by the composite approach. Relative to CC3/aug-cc-pVTZ, the excitation energy deviation decreases from $-0.38$ eV with CC2 to $-0.02$ eV with CC2/3, while the oscillator strength deviation decreases from $11.8$\% to $-3.70$\%. In contrast, hydrogen peroxide exhibits more variable behaviour. For the S$_2$($n3s$) transition, the excitation energy is improved (-0.030 eV (CC2/3) vs -0.478 eV (CC2)) but the oscillator strength is degraded upon the use of CC2/3 (-81.4\% (CC2/3) vs -56.6\% (CC2)), whereas for the higher-lying S$_4$($n3s$) transition, both quantities are improved -- -0.06 eV and 0.63\% (CC2/3) vs -0.46 eV and -4.71\% (CC2). 
CC2/3 also leads to an improvement of vertical transitions with a significant valence-Rydberg mixing. 
For example, the second $n\sigma^\ast$ state of methyl hydroperoxide exhibits valence-Rydberg mixing, leading to a CC2/aug-cc-pVTZ error of -0.55 eV, a CC3/def2-SVPD error of 0.40 eV, and as such a rather large correction of 0.49 eV for CC2/3, leading to an error of only -0.06 eV for CC2/3. 
These examples highlight that the effectiveness of the composite correction depends strongly on the underlying excited-state character and the quality of the CC2 results. Furthermore, if CC2 does not provide a qualitatively correct description of an excited state, reliable state mapping onto CC3 becomes impossible and the CC2/3 formalism cannot be employed with confidence. This limitation is particularly important for doubly excited states, where deficiencies in CC2 prevent the construction of a meaningful composite correction. 

Taken together, the results discussed above show that CC2/3 constitutes an appealing compromise in the family of composite electronic-structure methods for low-lying valence states that is capable of recovering near-CC3 accuracy. It occupies a favourable position on the cost-accuracy landscape, lending itself towards benchmarking calculations at and beyond the Franck-Condon region,\cite{jbone25darkstates} prediction of photoabsorption cross-sections for atmospheric compounds,\cite{prlj2021calculating,prlj2023deciphering} or the study of larger molecular systems that are typically out of reach of CC3.
We have also shown how the size of the small basis set used in the CC2/3 formalism can be optimally selected for a given purpose in order to maximise the computational savings. However, it is worth noting that the approach can only be used where mapping between CC2 and CC3 is possible -- limiting the applicability of CC2/3 to primarily low-lying valence excited electronic states. Care must be taken when studying molecules where Rydberg states and valence-Rydberg mixing may become problematic, and double excitations currently remain outside of the realm of CC2/3. Aside from this, CC2/3 offers an ideal and promising avenue for excited-state calculations of valence transitions and has a role in future benchmarking studies in and beyond the Franck-Condon region.

\begin{acknowledgement}
The authors thank Denis Jacquemin for stimulating discussions on composite methods for excited electronic states. The authors also thank Pierre-François Loos for support with extracting reference data from the QUESTDB database, and Veronika Juraskova for feedback on the manuscript.

Anthropic’s Claude (Opus 5.5) was used during the final preparation stage of this work to cross-check the consistency of the presented statistics.

This project has received funding from the European Union (ERC Consolidator, ISPAMIA, project number 101229789) and from EPSRC with the grants EP/V026690/1, EP/Y01930X/1, and EP/X026973/1. This work was carried out using the computational facilities of the Advanced Computing Research Centre, University of Bristol -- \url{https://www.bristol.ac.uk/acrc/}. The authors acknowledge the use of resources provided by the Isambard 3 Tier-2 HPC Facility. Isambard 3 is hosted by the University of Bristol and operated by the GW4 Alliance (\url{https://gw4.ac.uk}) and is funded by UK Research and Innovation; and the Engineering and Physical Sciences Research Council [EP/X039137/1].
\end{acknowledgement}

\begin{suppinfo}
Full computational details, absolute deviations for oscillator strengths, and discussion on LR-CC and EOM-CC frameworks for oscillator strengths. (PDF) \\
The data generated by this work (excitation energies, oscillator strengths, molecular geometries, scripts, and template inputs) is provided in a zip file. (ZIP)
\end{suppinfo}

\providecommand{\latin}[1]{#1}
\makeatletter
\providecommand{\doi}
  {\begingroup\let\do\@makeother\dospecials
  \catcode`\{=1 \catcode`\}=2 \doi@aux}
\providecommand{\doi@aux}[1]{\endgroup\texttt{#1}}
\makeatother
\providecommand*\mcitethebibliography{\thebibliography}
\csname @ifundefined\endcsname{endmcitethebibliography}  {\let\endmcitethebibliography\endthebibliography}{}

\end{document}